\documentclass[aps,pra,reprint,nofootinbib,a4paper,superscriptaddress,floatfix]{revtex4-2}
\usepackage{bm,latexsym,amsmath,amssymb,amsfonts,mathrsfs}
\usepackage{graphicx}
\usepackage{capt-of}
\usepackage{url}
\usepackage{physics}
\usepackage{color}
\definecolor{opgreen}{rgb}{0,0.6,0}
\definecolor{opphase}{rgb}{1,0,0}
\definecolor{oporange}{rgb}{1,0.5,0}
\definecolor{opyellow}{rgb}{0.70,0.50,0}
\definecolor{opmagenta}{rgb}{0.82,0.16,0.55}
\definecolor{opcyan}{rgb}{0,0.55,0.58}
\usepackage{braket}
\usepackage{bbm}
\usepackage{indentfirst}
\usepackage[hidelinks,breaklinks=true,pdfencoding=auto,hypertexnames=false]{hyperref}

\newsavebox{\settingsPanel}
\newsavebox{\mapPanel}
\newsavebox{\ratePanel}
\newsavebox{\statePanel}

\newcommand{\lead}[1]{\par\medskip\noindent\textit{#1.---}\ignorespaces}
\begin{document}
\title{Finite-time detectability of gravity-induced entanglement in a laser interferometer}

\author{Kosei Hatakeyama}
\email{koseihtkym998@gmail.com}
\affiliation{Department of Physics, Kyushu University, 744 Motooka, Nishi-Ku, Fukuoka 819-0395, Japan}
\date{\today}
\begin{abstract}
Gravity-induced entanglement offers a way to probe the quantum nature of gravity.
We simulate homodyne measurements of two interferometer mirrors to study how the homodyne angle and laser power affect detection within a given measurement time.
After three million seconds, our Wiener-filter reconstruction gives detection rates of 86.0\% for phase measurement at 30~nW and 83.0\% for an entanglement-enhancing angle at 60~nW.
Over the same interval, the detection rate is 9.5\% at 500~nW, where the theoretical entanglement is strongest among the settings studied.
At this power, fluctuations in the estimated position--momentum covariance often lead to reconstructions that violate the uncertainty relation or indicate no entanglement.
Finite-time detection thus depends on both the amount of entanglement and the precision of covariance reconstruction.
\end{abstract}
\maketitle

\lead{Introduction}
Testing the quantum nature of gravity remains a major experimental challenge.
One approach is to look for gravity-induced entanglement (GIE) between two initially independent masses~\cite{Bose2017,Marletto2017}.
Observing GIE would rule out models in which gravity acts only as a classical communication channel between the masses.
Bose \textit{et al.} proposed spin-dependent matter-wave interferometry with spatially superposed masses \cite{Bose2017}, whereas optomechanical schemes probe gravitationally coupled mechanical oscillators with light \cite{Krisnanda2020}.
Theoretical studies have explored GIE generation and amplification in a variety of systems~\cite{Krisnanda2020,Miao2020,Matsumura2020,Datta2021,Bose2022Mechanism,Plato2023,Miki2024Signature,Fujita2025Inverted,Kaku2025Sudden,Shiomatsu2025,Miki2026Pulsed}, including continuously monitored mirrors under feedback control~\cite{Miki2024}.
The weak gravitational coupling makes these experiments particularly sensitive to environmental decoherence~\cite{Bose2025Pathway,Bose2026Noise,Matsumoto2025}.

Even if the mirrors become entangled, a finite measurement may not resolve their quantum correlations.
A time-domain analysis estimated the uncertainty in the logarithmic negativity~\cite{Miki2024}, while a frequency-domain analysis quantified systematic and statistical errors in an entanglement criterion~\cite{Hatakeyama2026Squeezed}.
For a space-based interferometer inspired by LISA Pathfinder, Matsumoto \textit{et al.}~\cite{Matsumoto2025} simulated finite records of optical phase measurements ($\theta=\pi/2$) at a single measurement strength.
Fukuzumi \textit{et al.}~\cite{Fukuzumi2026} subsequently showed that varying the homodyne angle can enhance stationary GIE.

It remains unclear whether this enhancement allows GIE to be detected sooner.
The stationary conditional covariance matrix determines the entanglement but does not specify how much its estimated entries fluctuate across finite records.
These fluctuations can lead to violations of the uncertainty relation in the reconstruction.

We vary the angle and power at fixed intrinsic damping and simulate many realizations of thermal and optical noise.
From each pair of homodyne records, we reconstruct the causal conditional covariance matrix~\cite{Meng2022,Hatakeyama2026} and test whether it describes a physical, entangled state.
Some settings yield higher detection rates in less time despite weaker stationary GIE.

\begin{figure}[!htbp]
 \centering
 \includegraphics[width=.88\columnwidth]{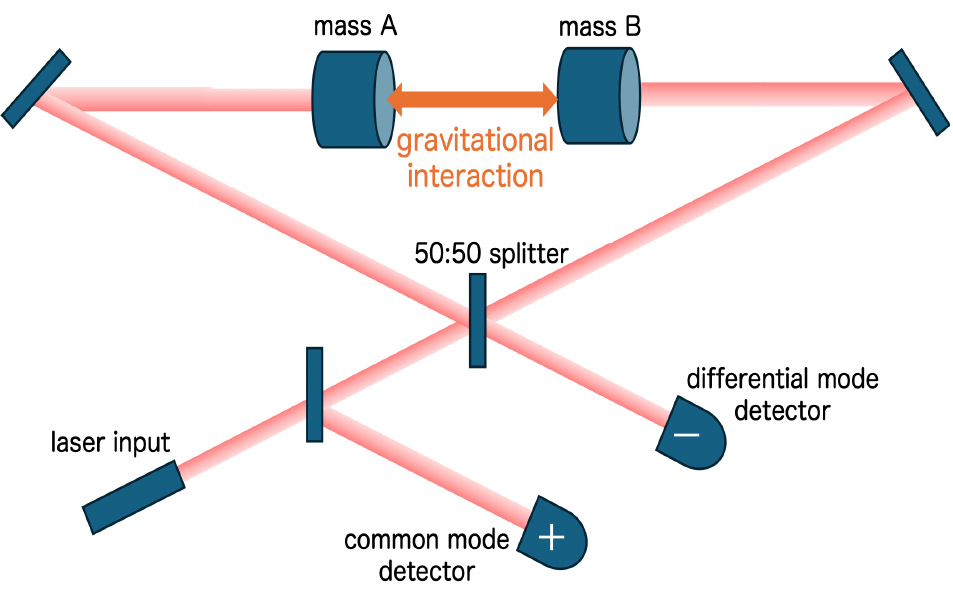}
 \caption{A schematic plot of two gravitationally coupled mirrors.
 The signs label the mechanical modes measured at the two outputs, both at homodyne angle $\theta$.}
 \label{fig:setup}
\end{figure}

\lead{Conditional state and entanglement}
\label{sec:model}
In the Michelson interferometer shown in FIG.~\ref{fig:setup}, laser light interacts with the two mirrors from opposite sides.
We take both displacements as positive from A to B, so the difference of the arm-length changes probes common motion ($+$) and their sum probes differential motion ($-$).
We describe each mode using linearized optomechanics~\cite{Chen2013,Aspelmeyer2014,Miki2024Signature,Miki2024} and dimensionless position and momentum $\bm r_\pm=(q_\pm,p_\pm)^{\mathsf T}$, with $[q_\pm,p_\pm]=2i$ and unit vacuum variance in each quadrature.
A common displacement leaves the mirror separation unchanged, so the common mode retains the mechanical frequency $\Omega_+=\Omega$.
In the differential mode, bringing the mirrors closer strengthens their attraction and weakens the restoring force.
The fractional reduction in the differential-mode spring constant is $\epsilon=4Gm\Lambda/(L^3\Omega^2)$, where $G$ is Newton's constant, $m$ the mass of each mirror, $L$ their equilibrium center separation, and $\Lambda$ the form factor for their cylindrical shape~\cite{Matsumoto2025}.
For our mirrors and mechanical frequency, $\epsilon\simeq0.516$ gives $\Omega_-=\Omega\sqrt{1-\epsilon}$.

\begin{samepage}
In the low-frequency limit at zero cavity detuning, the equations of motion are
\begin{align}
 \dot q_\pm&=\Omega_\pm p_\pm,\nonumber\\
 \dot p_\pm&=-\Omega_\pm q_\pm-\Gamma p_\pm+w_\pm+F_{\mathrm{fb}}^\pm.
 \label{eq:motionreadout}
\end{align}
\end{samepage}
$\Gamma$ is the mechanical damping rate, $w_\pm$ contains thermal and radiation-pressure force noise, and $F_{\mathrm{fb}}^\pm$ is the measurement-based feedback force.
The two homodyne records obey
\begin{align}
 I_\pm&=c_\pm q_\pm+v_\pm,\qquad c_\pm=\alpha_\pm\sin\theta,
 \label{eq:measurement}
\end{align}
where $\theta$ is measured from the optical amplitude quadrature, $\alpha_\pm$ sets the radiation-pressure noise amplitude, and $v_\pm$ is optical shot noise.
Noise inputs in different modes are independent.
In the Markov and adiabatic approximations, the symmetrized noise correlations within each mode are
\begin{align*}
 \tfrac12\langle\{w_\pm(t),w_\pm(t')\}\rangle
 &=\big[2\Gamma(2n_{\mathrm{th}}^\pm+1)+\alpha_\pm^2\big]\delta(t-t'),\\
 \tfrac12\langle\{v_\pm(t),v_\pm(t')\}\rangle&=\delta(t-t'),\\
 \tfrac12\langle\{w_\pm(t),v_\pm(t')\}\rangle&=\alpha_\pm\cos\theta\,\delta(t-t'),
\end{align*}
where $n_{\mathrm{th}}^\pm$ is the thermal occupation number.
Both modes use the same $\theta$ to avoid a measurement-induced asymmetry unrelated to gravity.
The high-pass feedback force is obtained from the homodyne record \cite{Matsumoto2025,Fukuzumi2026},
\begin{align}
 F_{\mathrm{fb}}^\pm(t)&=-\frac{1}{c_\pm}\int_{-\infty}^{t}G_{\mathrm{fb}}(t-s)I_\pm(s)\,ds.
 \label{eq:feedbackkernel}
\end{align}
The high-pass filter $G_{\mathrm{fb}}$ provides viscous damping below its cutoff \cite{Genes2008Feedback}.
At the low intrinsic dissipation required here for GIE, the mechanical energy relaxation time $1/\Gamma$ far exceeds the measurement time, so we use this additional damping to establish stationary mirror motion.

For the causal conditional mean $\widetilde{\bm r}_\pm(t)=\langle\bm r_\pm(t)\rangle_{I(t'\leq t)}$, define $\delta\bm r_\pm=\bm r_\pm-\widetilde{\bm r}_\pm$ and $V_{ij}^\pm=\tfrac12\langle\{\delta r_i^\pm,\delta r_j^\pm\}\rangle_I$.
We obtain the theoretical value of the stationary causal conditional covariance $V^\pm$ by solving
\begin{align}
 0&=A_\pm V^\pm+V^\pm A_\pm^{\mathsf T}+N_\pm-K_\pm M K_\pm^{\mathsf T}.
 \label{eq:riccati}
\end{align}
$A_\pm$ and $N_\pm$ are the mechanical drift and diffusion matrices, and $C_\pm=(c_\pm,0)$ gives the response to the mechanical quadratures in Eq.~\eqref{eq:measurement}.
The Kalman gain is $K_\pm=(V^\pm C_\pm^{\mathsf T}+L_\pm)/M$, where $L_\pm$ gives the correlations between mechanical noise and optical shot noise and $M=1$ is the vacuum shot-noise spectrum.
Known measurement-based feedback acts identically on the system and causal estimate, cancelling from the conditional covariance \cite{Fukuzumi2026}.
It still affects the conditional mean, optical spectrum, and Wiener filters.

To evaluate entanglement between the mirrors, we transform the mode covariances to the two-mirror basis, $V=S(V^+\oplus V^-)S^{\mathsf T}$.
The transformation $S$ first expresses both modes in units set by $\Omega$ and then takes their normalized sum and difference~\cite{Fukuzumi2026,Miki2024}.
The diagonal blocks $A$ and $B$ describe the individual mirrors, and the off-diagonal block $C$ contains their correlations.
The logarithmic negativity of this causal conditional state is~\cite{Simon2000,Vidal2002,Giedke2001}
\begin{align}
 E_N&=\max\!\left\{0,-\frac12\log_2\!\left[\frac{\Sigma-\sqrt{\Sigma^2-4\det V}}{2}\right]\right\},
 \label{eq:entanglement}
\end{align}
where $\Sigma=\det A+\det B-2\det C$.
For a physical two-mode Gaussian state, $\beta(V)=\Sigma-\det V$ exceeds one exactly when the state is entangled ($E_N>0$).

\lead{Reconstruction from the measurement record}
\label{sec:reconstruction}
We estimate each quadrature ($j=q,p$) from the past and future parts of a homodyne record using causal and anti-causal Wiener filters $\overrightarrow H_j^\pm$ and $\overleftarrow H_j^\pm$, respectively.
Both filters include feedback processes.
Their normalized difference defines the relative Wiener filter \cite{Meng2022,Hatakeyama2026}
\begin{align}
 H_j^\pm&=\frac{\overrightarrow H_j^\pm-\overleftarrow H_j^\pm}{\sqrt2}.
 \label{eq:relativefilters}
\end{align}
Writing $\mathcal S_{II}^\pm$ for the two-sided spectrum estimated from each homodyne record, we reconstruct all three independent covariance components as
\begin{align}
 \mathcal V_{qq}^\pm&=\int\frac{d\omega}{2\pi}|H_q^\pm|^2\mathcal S_{II}^\pm,\nonumber\\
 \mathcal V_{pp}^\pm&=\int\frac{d\omega}{2\pi}|H_p^\pm|^2\mathcal S_{II}^\pm,\nonumber\\
 \mathcal V_{qp}^\pm&=-\int\frac{d\omega}{2\pi}\operatorname{Re}[\overrightarrow H_q^\pm(\overrightarrow H_p^\pm)^*]\mathcal S_{II}^\pm.
 \label{eq:reconstruction}
\end{align}
This procedure requires neither a fit to the spectrum nor an estimate of the unconditional covariance.
We use causal filters for the position--momentum covariance because the relative filters give zero for this component by symmetry.

Using the exact stationary spectrum $S_{II}^\pm$ in Eq.~\eqref{eq:reconstruction} gives the theoretical reconstruction $\widehat V^\pm$.
Transforming $\widehat V^\pm$ and $\mathcal V^\pm$ to the two-mirror basis gives $\widehat V$ and $\mathcal V$, respectively.
Thus $\beta=\beta(V)$ refers to the causal state, $\widehat\beta=\beta(\widehat V)$ to its theoretical reconstruction, and $\beta(\mathcal V)$ to a single trial.
The reconstruction bias is the difference $\widehat V^\pm-V^\pm$ that remains even with the exact spectrum~\cite{Hatakeyama2026}.
The remaining difference $\mathcal V^\pm-\widehat V^\pm$ includes random fluctuations and finite-record or numerical offsets.
Feedback does not change $V^\pm$, but it enters the spectrum and filters used to calculate $\widehat V^\pm$.

At each setting and time $T$, the GIE detection rate is the fraction of all trials that pass two tests.
We first require positive variances and the uncertainty bound in each mode.
We then apply the window defined in Ref.~\cite{Matsumoto2025} for the probability of observing GIE, $P_{\mathrm{obs}}^{\mathrm{GIE}}$.
With $\Delta_\beta=\beta(V)-1$, we require
\begin{align}
 \det\mathcal V^\pm&\geq1,\qquad 1<\beta(\mathcal V)<1+2\Delta_\beta.
 \label{eq:detectionwindow}
\end{align}
The lower bound on $\beta(\mathcal V)$ selects entangled states.
The upper bound excludes overestimates of $\beta(V)$ by $\Delta_\beta$ or more.
The window thus tests agreement with theory to a tolerance that depends on the setting.
All settings studied have $E_N>0$, so the rate measures how often this procedure detects GIE when it is present.

\begin{lrbox}{\settingsPanel}
\begin{minipage}[t]{.48\textwidth}
\vspace{0pt}
 \centering\small\setlength{\tabcolsep}{2pt}
\begin{tabular}{|l|c|r|r|r|r|}
\hline\hline
ID & Symbol & $P_{\mathrm{in}}$ (nW) & $\theta$ (rad) & $E_N$ & $\beta\to\widehat\beta$ \\
\hline
P30 & \textcolor{opphase}{$\square$} & 30 & $\pi/2$ & 0.130 & $1.10\to 1.11$ \\ \hline
P60 & \textcolor{opphase}{$\bullet$} & 60 & $\pi/2$ & 0.136 & $1.07\to 1.07$ \\ \hline
Q60 & \textcolor{oporange}{$\blacktriangleleft$} & 60 & $\pi/4$ & 0.0586 & $1.03\to 1.04$ \\ \hline
O60 & \textcolor{opgreen}{$\times$} & 60 & 2.548 & 0.277 & $1.41\to 1.41$ \\ \hline
O500 & \textcolor{opgreen}{$\blacktriangle$} & 500 & 2.988 & 1.21 & $8.62\to 9.09$ \\ \hline
\hline\hline
\end{tabular}
\par\smallskip
 \captionof{table}{Stationary theory for the five representative settings marked in FIG.~\ref{fig:operatingmap}.
 $E_N$ is the logarithmic negativity of the causal conditional state, and the last column compares its $\beta$ with $\widehat\beta$ from the theoretical reconstruction.
 The homodyne angle is $\pi/2$ for P (phase measurement), $\pi/4$ for Q, and $\theta_{\mathrm{opt}}^+$ for O.}
 \label{tab:settings}
\end{minipage}
\end{lrbox}
\begin{lrbox}{\mapPanel}
\begin{minipage}[t]{.48\textwidth}
\vspace{0pt}
 \centering
 \includegraphics[width=\linewidth,trim=0 6bp 0 5bp,clip]{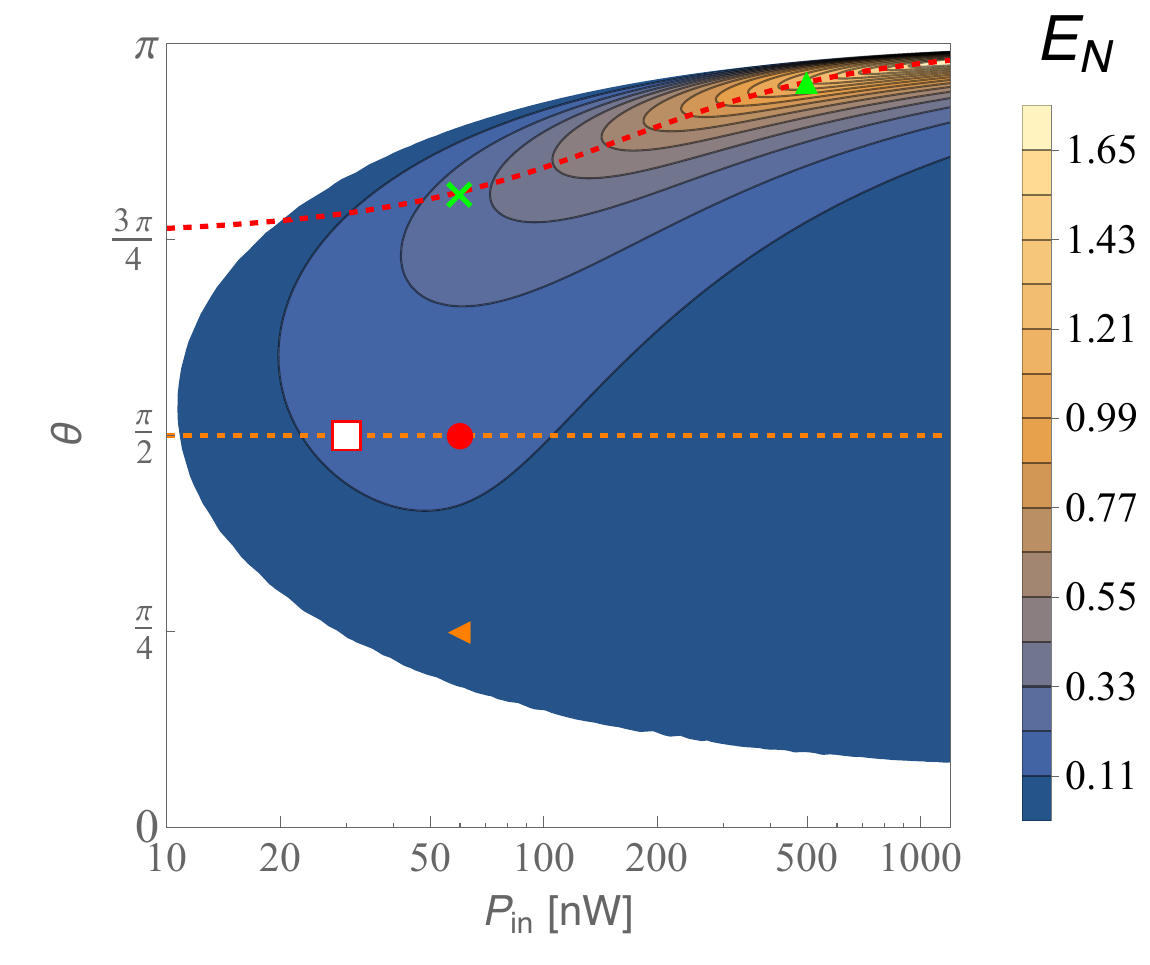}
 \captionof{figure}{Stationary causal logarithmic negativity $E_N$ as a function of homodyne angle and laser power.
 The red dotted curve gives $\theta_{\mathrm{opt}}^+$ and the orange horizontal line marks phase measurement ($\theta=\pi/2$).
 Symbols identify the settings in Table~\ref{tab:settings}.}
 \label{fig:operatingmap}
\end{minipage}
\end{lrbox}

\begin{lrbox}{\ratePanel}
\begin{minipage}[t]{.48\textwidth}
\vspace{0pt}
 \centering
 \includegraphics[width=\linewidth,trim=0 6bp 0 5bp,clip]{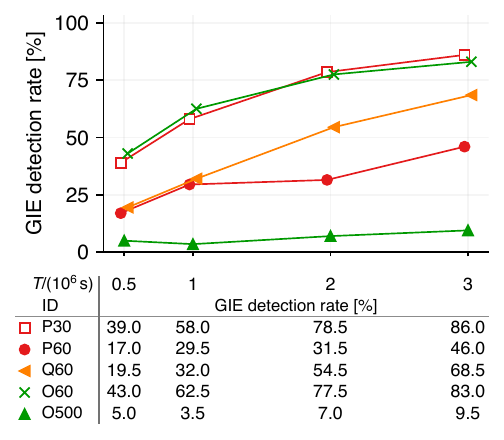}
 \captionof{figure}{Simulated GIE detection rates.
 Each entry gives the percentage of 200 trials satisfying Eq.~\eqref{eq:detectionwindow} at the indicated time.
 Successive times use longer portions of the same records.
 Markers are offset horizontally for visibility.}
 \label{fig:earlydetection}
\end{minipage}
\end{lrbox}

\begin{lrbox}{\statePanel}
\begin{minipage}[t]{.48\textwidth}
\vspace{0pt}
 \centering
 \includegraphics[width=\linewidth]{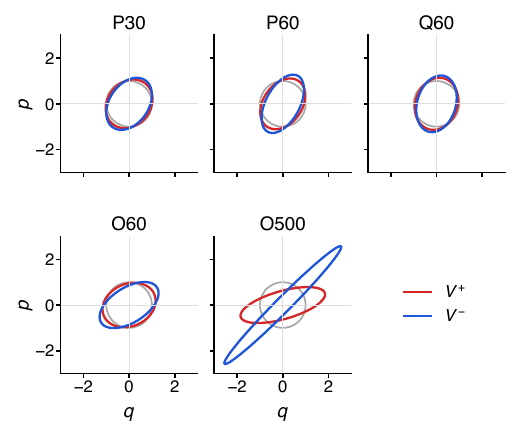}
 \captionof{figure}{Stationary conditional covariance ellipses in the $(q,p)$ plane for the five representative settings.
 Red and blue show the common ($+$) and differential ($-$) modes, respectively.
 The gray circle has radius 1 and represents the vacuum-fluctuation scale.}
 \label{fig:phasespace}
\end{minipage}
\end{lrbox}

\lead{Representative operating points and detection rates}
\label{sec:angles}
\label{sec:results}
We simulate homodyne angles in the range $0<\theta<\pi$.
At $\theta=0,\pi$, the response $c_\pm$ vanishes, so neither homodyne record carries information about position.

Ref.~\cite{Fukuzumi2026} showed that stationary GIE can be enhanced at angles where the common-mode momentum variance $V_{pp}^+$ is small.
At zero detuning the corresponding angle is
\begin{align}
 \theta_{\mathrm{opt}}^+&\equiv-\frac12\arctan\!\left(\frac2{\zeta_+}\right)\pmod\pi.
 \label{eq:angle}
\end{align}
Here $\zeta_\pm=\eta_\pm+\xi_\pm$ combines the thermal noise strength $\eta_\pm=2\Gamma(2n_{\mathrm{th}}^\pm+1)/\Omega_\pm$ and the radiation-pressure noise strength $\xi_\pm=\alpha_\pm^2/\Omega_\pm$, both normalized by the mechanical frequency $\Omega_\pm$.

\begin{figure}[!tbp]
\centering\usebox{\mapPanel}
\end{figure}
\begin{figure}[!tbp]
\centering
\usebox{\settingsPanel}\par\medskip
\usebox{\ratePanel}
\end{figure}

The operating points differ only in homodyne angle $\theta$ and input laser power $P_{\mathrm{in}}$.
The mirror mass is $m=1\,\mathrm g$ and the arm length is $\ell=10\,\mathrm{cm}$.
We use mechanical frequency $\Omega=2\pi\times0.4\,\mathrm{mHz}$, intrinsic damping rate $\Gamma=2\pi\times1.1\times10^{-19}\,\mathrm{s^{-1}}$, and bath temperature $T_{\text{env}}=1\,\mathrm K$.
The laser frequency is $\omega_L=2\pi\times2.818\times10^{14}\,\mathrm{s^{-1}}$.
For a single reflection in each arm, the measurement strength is $\alpha_\pm=2\sqrt{\omega_L P_{\mathrm{in}}/(m\Omega_\pm c^2)}$, where $c$ is the speed of light.
This is the low-frequency limit of the effective optical model with linewidth $\kappa=2c/\ell$ used in the Supplemental Material.
The feedback gain and cutoff are $g_{\mathrm{fb}}=5\times10^{-3}$ and $\omega_{\mathrm{fb}}=10\Omega$.
We assume ideal detection and use the known model parameters in the Wiener filters.

FIG.~\ref{fig:operatingmap} and Table~\ref{tab:settings} show five settings chosen to distinguish the effects of angle and power.
At 60~nW we compare phase measurement ($\theta=\pi/2$, P60), $\theta=\pi/4$ (Q60), and the GIE-enhancing angle $\theta_{\mathrm{opt}}^+$ (O60).
We then vary the power in two ways.
For phase measurement we halve it to 30~nW (P30) to approximate the measurement strength of Ref.~\cite{Matsumoto2025}.
At our mechanical frequency of 0.4~mHz, about 31~nW would reproduce the common-mode response $\alpha_+=0.031\,\mathrm{s}^{-1/2}$ used there at 0.25~mHz.
For O500 we raise the power to 500~nW and adjust $\theta_{\mathrm{opt}}^+$ according to Eq.~\eqref{eq:angle}.
The Supplemental Material gives all 13 settings.
At every setting, $V$ and $\widehat V$ are physical and $\widehat\beta$ lies inside the detection window.

At each representative setting we simulate 200 independent trials, sampling the homodyne records every $0.1\,\mathrm s$.
We analyze each record at $T=(0.5,1,2,3)\times10^6\,\mathrm s$ from the start of the simulation.
We discard the first $10^5\,\mathrm s$ to reduce the effect of initial transients.
The four steps for each trial are as follows.
\begin{enumerate}
\setlength{\itemsep}{0pt}
\setlength{\parsep}{0pt}
\interlinepenalty=10000\relax
\item Generate the two homodyne records $I_\pm(t)$ by Euler--Cromer evolution with feedback, thermal noise, and both optical vacuum quadratures.
The modes have independent noise realizations, each reused across settings for the corresponding trial.
\item Estimate each spectrum $\mathcal S_{II}^\pm$ by averaging squared discrete Fourier amplitudes of Hann-windowed segments with 50\% overlap (Welch's method~\cite{Welch1967}).
\item Integrate each spectrum with the Wiener-filter weights in Eq.~\eqref{eq:reconstruction} to reconstruct the covariances $\mathcal V^\pm$, then transform them to the two-mirror basis.
\item First check that each mode has positive reconstructed variances and satisfies $\det\mathcal V^\pm\geq1$.
For trials that pass in both modes, use $\beta(\mathcal V)=\Sigma-\det\mathcal V$ to test for entanglement and count a detection if it lies in the window in Eq.~\eqref{eq:detectionwindow}.
\end{enumerate}

FIG.~\ref{fig:earlydetection} shows how the detection rate changes with measurement time.
For phase measurement at 60~nW, the rate reaches 46.0\% after three million seconds.
Halving the power gives a rate of 58.0\% after one million seconds, although the theoretical logarithmic negativity decreases slightly (Table~\ref{tab:settings}).
Keeping the power at 60~nW and changing only the angle to $\theta_{\mathrm{opt}}^+$ gives 62.5\% after one million seconds.

After three million seconds, the rate reaches 86.0\% for phase measurement at 30~nW.
Of the 200 trials, 183 yield physical states, and 11 of these exceed the upper bound in Eq.~\eqref{eq:detectionwindow}, leaving 172 detections.
At 60~nW the rates are 68.5\% for Q60 and 83.0\% for O60.
Along $\theta_{\mathrm{opt}}^+$, increasing the power from 60 to 500~nW raises $E_N$ from 0.277 to 1.21, the largest value among all 13 settings, yet the detection rate falls to 9.5\%.

The highest rates at three million seconds among all 13 settings are 91.5\% for O30 ($\theta_{\mathrm{opt}}^+$ at 30~nW) and 90.5\% for M60 (the angle minimizing $V_{pp}^-$ at 60~nW), followed by P30 (Supplemental Material, Table~\ref{tab:allsettings}).

Linear extrapolation from the rates at two and three million seconds gives approximately 99\% (O30), 97\% (M60), and 94\% (P30) at four million seconds.

\begin{figure}[!t]
\centering\usebox{\statePanel}
\end{figure}

\lead{Discussion of covariance fluctuations and detection}
We first consider the physicality test in Eq.~\eqref{eq:detectionwindow}.
In FIG.~\ref{fig:phasespace}, the area of each conditional covariance ellipse is $\pi\sqrt{\det V^\pm}$.
The uncertainty relation requires this area to be at least that of the unit vacuum circle, even when one quadrature is squeezed.
How often a reconstruction violates this bound depends on both the distance of $\det\widehat V^\pm$ from one and the spread of $\det\mathcal V^\pm$ across trials.

For the weak damping and high thermal occupation considered here, Eq.~\eqref{eq:riccati} gives $\det V^\pm-1\simeq 2\Gamma(2n_{\mathrm{th}}^\pm+1)/c_\pm^2$.
Since $c_\pm^2\propto P_{\mathrm{in}}\sin^2\theta$, the squared position response is half as large at P30 and Q60 as at P60.
At both settings, $\det V^\pm-1$ is therefore approximately twice its value at P60.

For phase measurement, halving the input power from 60 to 30~nW leaves $E_N$ nearly unchanged but increases $\det\widehat V^--1$ from 0.0496 to 0.107.
At three million seconds, the standard deviation of $\det\mathcal V^-$ also falls from 0.271 to 0.108 (Supplemental Material, Table~\ref{tab:fluctuations}).
Together, these changes help explain why both modes satisfy the uncertainty relation in 183 trials at P30 but only 108 at P60.

At 60~nW, changing the angle from $\pi/2$ to $\pi/4$ likewise increases the margin and reduces the spread of the differential-mode determinant.
Although $E_N$ falls by more than half, the number of physical reconstructions rises from 108 to 181.
Physical, entangled states are reconstructed in almost the same number of trials at Q60 and O60 (165 and 166, respectively).
The upper bound in Eq.~\eqref{eq:detectionwindow} accounts for nearly all of the difference in rates.
At Q60, $\beta(V)$ is closer to one, so the narrower window excludes 28 of the 165 trials, leaving 68.5\%.
At O60 all 166 pass, giving 83.0\%.

Along $\theta_{\mathrm{opt}}^+$, raising the power from 60 to 500~nW increases the common-mode momentum squeezing ($V_{pp}^+<1$).
The differential-mode covariance $V_{qp}^-$ grows from 0.675 (O60) to 6.50 (O500), as reflected in the elongation and tilt of its ellipse in FIG.~\ref{fig:phasespace}.
For the differential mode, $\det V^- = V_{qq}^- V_{pp}^- - (V_{qp}^-)^2$.
Subtracting the squared covariance from the product of the variances gives $1.70-0.46\simeq1.24$ at O60 and $43.63-42.24\simeq1.39$ at O500.
Thus $\det V^-$ lies slightly farther above the uncertainty bound at O500 than at O60.
At O500, however, the two large terms nearly cancel, so a small relative error in either term can produce a large error in $\det\mathcal V^-$.
The theoretical reconstructions give similar determinants, $\det\widehat V^-=1.23$ (O60) and $1.21$ (O500).
Yet after three million seconds, the standard deviation of $\det\mathcal V^-$ differs by a factor of 77, from 0.356 (O60) to 27.5 (O500).

\begin{samepage}
The trial means of $\mathcal V_{qp}^-$ are 0.657 (O60) and 6.43 (O500), each within 3\% of its causal theoretical value.
The relative standard deviation, defined as the sample standard deviation divided by the sample mean, is 34\% (O60) and 30\% (O500).
Despite this similarity, the absolute standard deviation grows from 0.222 to 1.93.
The determinant depends on the square of the covariance, so the same absolute error also has a larger effect at O500.
\par\end{samepage}

In Eq.~\eqref{eq:reconstruction}, the integrals for the position variance $\mathcal V_{qq}^-$ and the momentum variance $\mathcal V_{pp}^-$ use the relative Wiener filters.
The integral for the position--momentum covariance $\mathcal V_{qp}^-$ combines the causal Wiener filters for position and momentum.
At O500, a narrow band around the differential-mode resonance contributes most of $\widehat V_{qp}^-$ but little to either $\widehat V_{qq}^-$ or $\widehat V_{pp}^-$.
Trial-to-trial fluctuations in the measured spectrum near resonance therefore affect the reconstructed position--momentum covariance much more strongly than either variance.

For given diagonal entries, overestimating the positive $V_{qp}^-$ reduces the inferred determinant and can drive it below one.
Underestimating the covariance while it remains positive increases the determinant, and the reconstructed state can be physical yet separable.
At O500, 106 of the 200 trials fail the physicality test in at least one mode.
In all 84 trials that fail this test in the differential mode, $\mathcal V_{qp}^-$ exceeds the causal theoretical value.
Of the 94 trials with two physical modes, 74 give $\beta(\mathcal V)\leq1$, and all 74 underestimate $V_{qp}^-$.
The remaining 20 physical reconstructions indicate entanglement, with $\beta(\mathcal V)>1$.
In one of these 20 trials, $\beta(\mathcal V)$ exceeds the upper bound in Eq.~\eqref{eq:detectionwindow}.
We therefore count 19 detections in 200 trials (9.5\%).
\vskip\baselineskip
To identify which component limits detection, we reexamine the covariance matrices reconstructed from the simulated homodyne records in all 200 O500 trials.
We replace the $qq$, $pp$, or $qp$ component in one or both modes with its causal theoretical value and repeat both tests, leaving all other components unchanged.
Replacing the two position variances or the two momentum variances gives rates of 8.0\% and 9.0\%, respectively, close to the original 9.5\%.
Replacing only the differential-mode position--momentum covariance raises the rate to 58.0\%, and replacing this covariance in both modes raises it to 76.5\%.
This comparison identifies fluctuations in $\mathcal V_{qp}^-$ as a major limitation of the reconstruction in Eq.~\eqref{eq:reconstruction} at O500.

Although the exact spectrum gives $\widehat V_{qp}^-=V_{qp}^-$, estimates from individual records can vary widely.
With our Wiener-filter reconstruction at O500, the sample mean of $\mathcal V_{qp}^-$ differs from $V_{qp}^-$ by about 1\%, yet the relative standard deviation is 30\%.
Sakai and Matsumoto~\cite{Sakai2026} recently proposed a three-trajectory estimator that may reduce these fluctuations.

\lead{Summary}
We used Wiener filters to reconstruct the conditional covariance matrix of two mirrors from simulated homodyne records.
With the same intrinsic mechanical damping, the detection rate after three million seconds rose from 46.0\% to 86.0\% when we halved the laser power from 60 to 30~nW in phase measurement.
The latter setting approximates the phase measurement strength in Ref.~\cite{Matsumoto2025}.
At 60~nW, changing only the angle to $\theta_{\mathrm{opt}}^+$ gave 83.0\%.
In both cases the rate exceeded 46.0\% after one million seconds.

With this reconstruction, stronger theoretical GIE did not always lead to a higher detection rate.
At 60~nW, changing the angle from $\pi/2$ to $\pi/4$ weakened GIE but increased the detection rate because more reconstructed states satisfied the uncertainty relation.
Along $\theta_{\mathrm{opt}}^+$, raising the power from 60 to 500~nW more than quadrupled the logarithmic negativity, yet the rate fell to 9.5\%.
At 500~nW, the estimated differential-mode position--momentum covariance agreed closely with theory on average, but its fluctuations often led to an unphysical covariance matrix or a separable state.

Choosing the angle and power thus requires balancing the amount of GIE against the precision of covariance reconstruction.
The three-trajectory estimator of Sakai and Matsumoto~\cite{Sakai2026} may improve detection at 500~nW by reducing fluctuations in the position--momentum covariance.
Achieving sufficiently low noise at submillihertz frequencies remains challenging.
Shorter measurements could ease the requirement that the interferometer remain stable under these conditions.

\vspace{\baselineskip}
\begin{acknowledgments}
\begin{samepage}
The author thanks Akira Matsumura, Kazuhiro Yamamoto, Yanbei Chen, and Ryotaro Fukuzumi for helpful discussions and suggestions.
This work was supported by JSPS KAKENHI Grant No.~JP26KJ1820.
OpenAI Codex was used to assist with simulation code development, data analysis, figure preparation, and manuscript editing; the author takes full responsibility for the content, calculations, and conclusions.
\par
\end{samepage}
\end{acknowledgments}

\renewcommand{\bibsection}{\section*{References}}
\bibliographystyle{apsrev4-2}
\AddToHook{env/thebibliography/begin}{\def\baselinestretch{0.90}}
\bibliography{references}

\clearpage
\onecolumngrid
\raggedbottom
\appendix
\renewcommand{\appendixname}{Section}
\section*{Supplemental Material for ``Finite-time detectability of gravity-induced entanglement in a laser interferometer''}
\renewcommand{\dblfloatpagefraction}{0.6}
\renewcommand{\dbltopfraction}{0.85}
\renewcommand{\textfraction}{0.1}
\setcounter{secnumdepth}{2}

\section{Mirror model, dynamics, and measurement-based feedback}
\label{app:hamiltonian}
\label{app:optical}
\label{app:feedback}

\subsection{Mirror geometry}
\noindent\begin{minipage}[c]{.65\linewidth}
The mirrors are identical coaxial gold cylinders of mass $m=1\,\mathrm g$ and density $\rho=2\times10^4\,\mathrm{kg\,m^{-3}}$.
With radius $R=h/2$, the mass $m=\pi R^2 h\rho$ fixes their height at $h\simeq3.99\,\mathrm{mm}$.
Their equilibrium center separation is $L=1.1h\simeq4.39\,\mathrm{mm}$, as shown in axial section at right.
The form factor $\Lambda$ is the ratio of the axial gravitational force gradient between the cylinders to that between two point masses of the same mass and separation (Appendix~B of Ref.~\cite{Matsumoto2025}).
These dimensions give $\Lambda\simeq1.0349$ for ideal cylinders, and we use $\Lambda=1.034$ in the simulations.
\end{minipage}\hfill
\begin{minipage}[c]{.32\linewidth}
\centering\small\setlength{\unitlength}{.9pt}
\begin{picture}(144,94)
 \put(10,20){\framebox(50,50){}}
 \put(65,20){\framebox(50,50){}}
 \multiput(7,45)(5,0){24}{\line(1,0){2}}
 \put(35,45){\circle*{2.5}} \put(90,45){\circle*{2.5}}
 \put(35,32){\makebox(0,0){$A$}} \put(90,32){\makebox(0,0){$B$}}
 \thinlines
 \put(10,73){\line(0,1){10}} \put(60,73){\line(0,1){10}}
 \put(35,80){\vector(-1,0){25}} \put(35,80){\vector(1,0){25}}
 \put(35,84){\makebox(0,0)[b]{$h$}}
 \put(35,8){\line(0,1){10}} \put(90,8){\line(0,1){10}}
 \put(62.5,11){\vector(-1,0){27.5}} \put(62.5,11){\vector(1,0){27.5}}
 \put(62.5,7){\makebox(0,0)[t]{$L$}}
 \put(118,70){\line(1,0){11}} \put(118,45){\line(1,0){11}}
 \put(126,57.5){\vector(0,1){12.5}} \put(126,57.5){\vector(0,-1){12.5}}
 \put(131,57.5){\makebox(0,0)[l]{$R$}}
\end{picture}
\end{minipage}

\subsection{Hamiltonian, normal-mode dynamics, and optical measurement}
Let $Q_A,Q_B$ denote displacements along the line joining the mirror centers, with conjugate momenta $P_A,P_B$ and equal trap frequency $\Omega$.
For two point masses the Newtonian potential at the displaced separation is $-Gm^2/(L+Q_B-Q_A)$.
The traps balance the static attraction at $L$, so the leading gravitational term about equilibrium is quadratic in $Q_B-Q_A$.
For $|Q_B-Q_A|\ll L$, the Hamiltonian of the trapped cylinders to this order is, up to a constant,
\begin{align}
 H_{\mathrm{mech}}&=\sum_{j=A,B}\left(\frac{P_j^2}{2m}+\frac{m\Omega^2Q_j^2}{2}\right)-\frac{\Lambda Gm^2}{L^3}(Q_B-Q_A)^2.
 \label{eq:balancedhamiltonian}
\end{align}
In the canonical coordinates $Q_\pm=(Q_A\pm Q_B)/\sqrt2$ and $P_\pm=(P_A\pm P_B)/\sqrt2$, the quadratic Hamiltonian takes the form
\begin{align}
 H_{\mathrm{mech}}&=\sum_\pm\left(\frac{P_\pm^2}{2m}+\frac{m\Omega_\pm^2Q_\pm^2}{2}\right),
\end{align}
where
\begin{align}
 \Omega_+&=\Omega,\qquad \Omega_-=\Omega\sqrt{1-\epsilon},\qquad \epsilon=\frac{4Gm\Lambda}{L^3\Omega^2}.
\end{align}
Gravity softens the differential mode because the interaction depends only on relative displacement.
The differential mode is stable for $0\leq\epsilon<1$.
We define dimensionless mechanical quadratures by
\begin{align}
 q_\pm&=\sqrt{\frac{2m\Omega_\pm}{\hbar}}Q_\pm,\qquad p_\pm=\sqrt{\frac{2}{\hbar m\Omega_\pm}}P_\pm,
 \label{eq:mechanicalquadratures}
\end{align}
so that $[q_\pm,p_\pm]=2i$ and each vacuum quadrature has unit variance.
Restoring the coupling to the bath, optical field, and feedback controller gives the Langevin equations
\begin{align}
 \dot q_\pm&=\Omega_\pm p_\pm,\qquad \dot p_\pm=-\Omega_\pm q_\pm-\Gamma p_\pm+w_\pm+F_{\mathrm{fb}}^\pm.
 \label{eq:normalmodeeom}
\end{align}
$\Gamma$ describes intrinsic mechanical damping, $w_\pm$ combines thermal and radiation-pressure forces, and $F_{\mathrm{fb}}^\pm$ is the feedback force calculated from the homodyne record.

We represent the optical response of the Michelson interferometer in FIG.~\ref{fig:setup} by the low-frequency limit of an effective cavity model.
In the frame rotating at the laser frequency $\omega_L$, the amplitude and phase fluctuations $x_\pm,y_\pm$ of the effective optical modes obey $[x_\pm,y_\pm]=2i$.
The linearized optomechanical interaction is $H_{\mathrm{int}}/\hbar=\sum_\pm g_\pm q_\pm x_\pm$, so the radiation-pressure term in $\dot p_\pm$ is $-2g_\pm x_\pm$.
For a balanced interferometer with input power $P_{\mathrm{in}}$ and zero detuning ($\Delta=\omega_L-\omega_c=0$), the linearized coupling is~\cite{Hatakeyama2026Squeezed,Fukuzumi2026}
\begin{align}
 g_\pm^2=\frac{\omega_cP_{\mathrm{in}}}{m\Omega_\pm\ell^2\kappa},\qquad \alpha_\pm=\frac{4g_\pm}{\sqrt\kappa},\qquad \kappa=\frac{2c}{\ell},
 \label{eq:couplingdefinitions}
\end{align}
where $\omega_c$ is the optical resonance frequency, $\kappa$ the linewidth, $\ell$ the arm length, and $c$ the speed of light.
Substituting $\kappa=2c/\ell$ into Eq.~\eqref{eq:couplingdefinitions} gives the single-reflection measurement strength used in the main text.
Since each probe in Ref.~\cite{Matsumoto2025} reflects from both mirrors, we compare the two setups using the common-mode phase response $\alpha_+$.

In the absence of optical loss, the optical quadratures obey
\begin{align}
 \dot x_\pm&=-\frac\kappa2x_\pm+\sqrt\kappa\,x_{\mathrm{in}}^\pm,\qquad \dot y_\pm=-\frac\kappa2y_\pm-2g_\pm q_\pm+\sqrt\kappa\,y_{\mathrm{in}}^\pm.
 \label{eq:cavityquadratures}
\end{align}
The input--output convention is $x_{\mathrm{out}}^\pm=x_{\mathrm{in}}^\pm-\sqrt\kappa\,x_\pm$ and $y_{\mathrm{out}}^\pm=y_{\mathrm{in}}^\pm-\sqrt\kappa\,y_\pm$.
Since $\kappa$ greatly exceeds the mechanical and Wiener-filter frequencies, we adiabatically eliminate the cavity \cite{Matsumoto2025,Fukuzumi2026}.
Eq.~\eqref{eq:cavityquadratures} then gives $x_{\mathrm{out}}^\pm\simeq-x_{\mathrm{in}}^\pm$ and $y_{\mathrm{out}}^\pm\simeq\alpha_\pm q_\pm-y_{\mathrm{in}}^\pm$.
The radiation-pressure force becomes $-2g_\pm x_\pm\simeq-\alpha_\pm x_{\mathrm{in}}^\pm$.
Including the normalized thermal input $p_{\mathrm{in}}^\pm$ gives the total force noise $w_\pm=\sqrt{2\Gamma}\,p_{\mathrm{in}}^\pm-\alpha_\pm x_{\mathrm{in}}^\pm$ in Eq.~\eqref{eq:normalmodeeom}.

The homodyne record $I_\pm=\cos\theta\,x_{\mathrm{out}}^\pm+\sin\theta\,y_{\mathrm{out}}^\pm$ then obeys
\begin{align}
 I_\pm&=c_\pm q_\pm+v_\pm,\qquad c_\pm=\alpha_\pm\sin\theta,\nonumber\\
 v_\pm&=-\cos\theta\,x_{\mathrm{in}}^\pm-\sin\theta\,y_{\mathrm{in}}^\pm.
 \label{eq:noisedefinitions}
\end{align}
At the bath temperature $T_{\text{env}}$ used here, the thermal occupation is $n_{\mathrm{th}}^\pm\simeq k_B T_{\text{env}}/(\hbar\Omega_\pm)$.
In the Markov approximation \cite{GardinerZoller2004,WallsMilburn2008}, the normalized thermal input has symmetrized white spectrum $2n_{\mathrm{th}}^\pm+1$, while the optical vacuum quadratures have unit spectra and zero symmetrized cross spectrum.
Thermal and optical inputs are independent, as are inputs of different normal modes.
The resulting correlations are
\begin{align}
 \frac12\langle\{w_\pm(t),w_\pm(t')\}\rangle&=\big[2\Gamma(2n_{\mathrm{th}}^\pm+1)+\alpha_\pm^2\big]\delta(t-t'),\nonumber\\
 \frac12\langle\{v_\pm(t),v_\pm(t')\}\rangle&=M\delta(t-t'),\nonumber\\
 \frac12\langle\{w_\pm(t),v_\pm(t')\}\rangle&=L_\theta^\pm\delta(t-t'),\qquad M=1,\qquad L_\theta^\pm=\alpha_\pm\cos\theta.
 \label{eq:noisecorrelations}
\end{align}
The correlation $L_\theta^\pm$ arises from the optical amplitude noise shared by the radiation-pressure force and the homodyne record and vanishes for phase measurement.
Writing $\bm r_\pm=(q_\pm,p_\pm)^{\mathsf T}$ collects the mechanical dynamics, measurement response, and noise correlations into
\begin{align}
 A_\pm&=\begin{pmatrix}0&\Omega_\pm\\-\Omega_\pm&-\Gamma\end{pmatrix},\quad b=\begin{pmatrix}0\\1\end{pmatrix},\quad
 C_\pm=(c_\pm,0),\quad N_\pm=\big[2\Gamma(2n_{\mathrm{th}}^\pm+1)+\alpha_\pm^2\big]bb^{\mathsf T},\quad L_\pm=bL_\theta^\pm.
 \label{eq:statematrices}
\end{align}
Thus $N_\pm$ is the diffusion matrix and $L_\pm$ gives the correlations of the mechanical noise with the optical shot noise in the conditional covariance equation.

\subsection{Measurement-based feedback}
With the convention $f(\omega)=\int dt\,e^{i\omega t}f(t)$, the high-pass feedback filter in Eq.~\eqref{eq:feedbackkernel} and its causal impulse response are
\begin{align}
 G_{\mathrm{fb}}(\omega)&=\frac{-i\omega g_{\mathrm{fb}}\omega_{\mathrm{fb}}}{\omega_{\mathrm{fb}}-i\omega},\qquad
 G_{\mathrm{fb}}(t)=g_{\mathrm{fb}}\omega_{\mathrm{fb}}\big[\delta(t)-\omega_{\mathrm{fb}}e^{-\omega_{\mathrm{fb}}t}\Theta(t)\big],
\end{align}
where $\Theta(t)$ is the Heaviside step function.
The delta function couples the instantaneous value $I_\pm(t)$ to the force with gain $-k_{\mathrm{fb}}^\pm$, where $k_{\mathrm{fb}}^\pm=g_{\mathrm{fb}}\omega_{\mathrm{fb}}/c_\pm$.
The memory variable $J_\pm$ contains an exponentially weighted integral of the earlier homodyne record.
Integrating the feedback force $F_{\mathrm{fb}}^\pm$ over $dt$ gives the momentum impulse
\begin{align}
 d\mathcal F_\pm&=-k_{\mathrm{fb}}^\pm I_\pm\,dt+k_{\mathrm{fb}}^\pm\omega_{\mathrm{fb}}J_\pm\,dt,\qquad
 J_\pm(t)=\int_{-\infty}^t e^{-\omega_{\mathrm{fb}}(t-t')}I_\pm(t')\,dt'.
 \label{eq:feedbacksplit}
\end{align}
The controller updates this memory according to $dJ_\pm=-\omega_{\mathrm{fb}}J_\pm\,dt+I_\pm\,dt$, extending the phase-measurement feedback in Eqs.~(A12) and (A13) of Ref.~\cite{Matsumoto2025} to other homodyne angles (see also Ref.~\cite{Fukuzumi2026}).

Let $dW_w^\pm=w_\pm\,dt$ and $dW_v^\pm=v_\pm\,dt$ be the force and shot-noise increments with correlations given by Eq.~\eqref{eq:noisecorrelations}.
The mechanical state increment and the homodyne record integrated over $dt$ obey
\begin{align}
 d\bm r_\pm&=A_\pm\bm r_\pm\,dt+b\,dW_w^\pm+b\,d\mathcal F_\pm,\qquad
 I_\pm\,dt=C_\pm\bm r_\pm\,dt+dW_v^\pm.
 \label{eq:itoequations}
\end{align}
The direct impulse in Eq.~\eqref{eq:feedbacksplit} contains the stochastic term $-k_{\mathrm{fb}}^\pm dW_v^\pm$, yet the full impulse is known from the measurement record up to and including that time.

\section{Conditional estimation and covariance reconstruction}
\label{app:conditional}
\label{app:filters}
\label{app:reconstruction}

\subsection{Conditional mean and covariance}
The optimal causal estimate $\widetilde{\bm r}_\pm=\langle\bm r_\pm(t)\rangle_{I(t'\leq t)}$ receives the same known feedback impulse as the mirrors.
It evolves under the mechanical drift, with a correction proportional to the difference between the observed and predicted homodyne increments,
\begin{align}
 d\widetilde{\bm r}_\pm&=A_\pm\widetilde{\bm r}_\pm\,dt+b\,d\mathcal F_\pm
       +K_\pm[I_\pm\,dt-C_\pm\widetilde{\bm r}_\pm\,dt],\qquad K_\pm=(V^\pm C_\pm^{\mathsf T}+L_\pm)/M.
 \label{eq:knowninputmean}
\end{align}
For the error $\bm e_\pm=\bm r_\pm-\widetilde{\bm r}_\pm$, subtracting Eq.~\eqref{eq:knowninputmean} from the mechanical equation in Eq.~\eqref{eq:itoequations} cancels both parts of the feedback impulse and gives
\begin{align}
 d\bm e_\pm&=(A_\pm-K_\pm C_\pm)\bm e_\pm\,dt+b\,dW_w^\pm-K_\pm dW_v^\pm.
 \label{eq:conditionalerror}
\end{align}
The covariance of the noise increment is $(N_\pm-L_\pm K_\pm^{\mathsf T}-K_\pm L_\pm^{\mathsf T}+K_\pm M K_\pm^{\mathsf T})\,dt$.
Inserting the Kalman gain from Eq.~\eqref{eq:knowninputmean} yields
\begin{align}
 \dot V^\pm&=A_\pm V^\pm+V^\pm A_\pm^{\mathsf T}+N_\pm-K_\pm M K_\pm^{\mathsf T}.
\end{align}
Its stationary limit is Eq.~\eqref{eq:riccati}, independent of the measurement-based feedback~\cite{Fukuzumi2026}.
The controller still affects the conditional mean, the homodyne spectrum, and the Wiener filters used for reconstruction.

Define the measurement rate $\lambda_\theta^\pm=c_\pm^2$ and the correlation parameter $\Lambda_\theta^\pm=c_\pm L_\theta^\pm$ for radiation-pressure noise and optical shot noise, both with units of inverse time.
The stationary Riccati equations are
\begin{align}
 0&=2\Omega_\pm V_{qp}^\pm-\lambda_\theta^\pm(V_{qq}^\pm)^2,\nonumber\\
 0&=\Omega_\pm(V_{pp}^\pm-V_{qq}^\pm)-\Gamma V_{qp}^\pm
 -(\lambda_\theta^\pm V_{qp}^\pm+\Lambda_\theta^\pm)V_{qq}^\pm,\nonumber\\
 0&=-2\Omega_\pm V_{qp}^\pm-2\Gamma V_{pp}^\pm+2\Gamma(2n_{\mathrm{th}}^\pm+1)+\alpha_\pm^2
                   -(c_\pm V_{qp}^\pm+L_\theta^\pm)^2.
\end{align}
For a nonzero position response $c_\pm$, the stabilizing solution is
\begin{align}
 V_{qq}^\pm&=\frac{\gamma_\theta^\pm-\Gamma}{\lambda_\theta^\pm},\qquad V_{qp}^\pm=\frac{(\gamma_\theta^\pm-\Gamma)^2}{2\Omega_\pm\lambda_\theta^\pm},\qquad V_{pp}^\pm=V_{qq}^\pm\left[\frac{(\omega_\theta^\pm)^2}{\Omega_\pm^2}-\frac{\Gamma(\gamma_\theta^\pm-\Gamma)}{2\Omega_\pm^2}\right],
 \label{eq:stationarycovariance}
\end{align}
where
\begin{align}
 \omega_\theta^\pm&=\sqrt[4]{\Omega_\pm^2\big(\Omega_\pm(\Omega_\pm+2\Lambda_\theta^\pm)+[2\Gamma(2n_{\mathrm{th}}^\pm+1)+\alpha_\pm^2]\lambda_\theta^\pm\big)},\quad \gamma_\theta^\pm=\sqrt{\Gamma^2-2\Omega_\pm(\Omega_\pm+\Lambda_\theta^\pm)+2(\omega_\theta^\pm)^2}.
 \label{eq:filterfrequencies}
\end{align}
Here $\omega_\theta^\pm$ and $\gamma_\theta^\pm$ are the characteristic frequency and damping rate of the causal estimation error~\cite{SantiagoCondori2020,Hatakeyama2026,Fukuzumi2026}.

The distance of each mode from the physicality bound follows directly from the stationary Riccati equation.
Taking the trace of Eq.~\eqref{eq:riccati} after multiplication by $(V^\pm)^{-1}$ gives
\begin{align}
 \det V^\pm&=\frac{[2\Gamma(2n_{\mathrm{th}}^\pm+1)+\lambda_\theta^\pm]V_{qq}^\pm}{\gamma_\theta^\pm+\Gamma}.
 \label{eq:modalphysicalitymargin}
\end{align}
For the parameters used here, we assume $2\Gamma\ll\lambda_\theta^\pm V_{qq}^\pm$ and $(2n_{\mathrm{th}}^\pm+1)V_{qq}^\pm\gg1$, so $\det V^\pm\simeq1+2\Gamma(2n_{\mathrm{th}}^\pm+1)/(\alpha_\pm^2\sin^2\theta)$.

\subsection{Wiener filters and record-based reconstruction}
Write the causal estimate in the frequency domain as $\widetilde{\bm r}_\pm(\omega)=\overrightarrow{\bm H}_\pm(\omega)I_\pm(\omega)$.
Fourier transformation of Eq.~\eqref{eq:knowninputmean} gives the causal Wiener filter $\displaystyle\overrightarrow{\bm H}_\pm(\omega)=[-i\omega\mathbf1-A_\pm+K_\pm C_\pm]^{-1}[K_\pm-bG_{\mathrm{fb}}(\omega)/c_\pm]$.
\begin{samepage}
In the susceptibility notation used for conditional mechanical squeezing \cite{SantiagoCondori2020,Fukuzumi2026}, its position and momentum components are
\begin{align}
 \overrightarrow H_q^\pm(\omega)
 &=\frac{(\omega_\theta^\pm)^2-\Omega_\pm^2-i\omega(\gamma_\theta^\pm-\Gamma)-\Omega_\pm G_{\mathrm{fb}}(\omega)}{c_\pm F'_\pm(\omega)},\quad
 \overrightarrow H_p^\pm(\omega)
 =\frac{(\gamma_\theta^\pm-\Gamma-i\omega)\overrightarrow H_q^\pm(\omega)-(\gamma_\theta^\pm-\Gamma)/c_\pm}{\Omega_\pm}.
 \label{eq:explicitfilters}
\end{align}
The denominator $F'_\pm(\omega)=(\omega_\theta^\pm)^2-i\gamma_\theta^\pm\omega-\omega^2$ sets the poles of the conditional-error susceptibility, and the feedback filter $G_{\mathrm{fb}}$ enters through the numerator of $\overrightarrow H_q^\pm$.
\end{samepage}

For the feedback-controlled model, $S_{II}^\pm$ is the theoretical stationary spectrum of the homodyne record $I_\pm$, and $S_{jI}^\pm$ is the cross spectrum between mechanical quadrature $j=q,p$ and that record \cite{Fukuzumi2026,Hatakeyama2026}.
Spectral factorization $S_{II}^\pm=S_{II}^{\pm,\mathrm c}S_{II}^{\pm,\mathrm{ac}}$, with $S_{II}^{\pm,\mathrm{ac}}=(S_{II}^{\pm,\mathrm c})^*$, gives the causal Wiener filter \cite{Hatakeyama2026},
\begin{align}
 \overrightarrow H_j^\pm&=\frac1{S_{II}^{\pm,\mathrm c}}\left[\frac{S_{jI}^\pm}{S_{II}^{\pm,\mathrm{ac}}}\right]_+,
\end{align}
where $[\cdot]_+$ retains the part whose time-domain kernel is supported at $t\geq0$.
For the measurement-based reconstruction of Refs.~\cite{Meng2022,Hatakeyama2026}, the anti-causal partners are
\begin{align}
 \overleftarrow H_q^\pm(\omega)&=[\overrightarrow H_q^\pm(\omega)]^*,\quad
 \overleftarrow H_p^\pm(\omega)=-[\overrightarrow H_p^\pm(\omega)]^*.
 \label{eq:anticausal}
\end{align}
The complex conjugation acts on the full Wiener filter, including the feedback controller pole.

The two-sided spectral density is defined by $\langle I_\pm(\omega)I_\pm(\omega')^*\rangle=2\pi\delta(\omega-\omega')S_{II}^\pm(\omega)$.
Inserting $S_{II}^\pm$ into Eq.~\eqref{eq:reconstruction} gives the theoretical reconstruction $\widehat V^\pm$~\cite{Meng2022,Hatakeyama2026}.
By Eqs.~\eqref{eq:relativefilters} and~\eqref{eq:anticausal}, the relative position filter $H_q^\pm$ is purely imaginary and the relative momentum filter $H_p^\pm$ is real at real frequencies.
Their symmetrized cross product vanishes, so these relative filters cannot reconstruct $V_{qp}^\pm$.
To see why the causal filters can reconstruct it, consider the stationary motion averaged over all homodyne records.
Since $\dot q_\pm=\Omega_\pm p_\pm$, the time derivative of the unconditional position variance is twice $\Omega_\pm$ times the symmetrized unconditional position--momentum covariance.
The derivative vanishes in the stationary state, so this unconditional covariance is zero.
By the law of total covariance, this zero is the sum of $V_{qp}^\pm$ and the covariance of the causal conditional means $\widetilde q_\pm$ and $\widetilde p_\pm$ across records.
With the exact stationary spectrum, the last line of Eq.~\eqref{eq:reconstruction} gives the negative of the covariance between these two conditional means, yielding $\widehat V_{qp}^\pm=V_{qp}^\pm$~\cite{Hatakeyama2026}.
The finite-record estimate $\mathcal V_{qp}^\pm$ still fluctuates from trial to trial.
For the diagonal entries, the relative-filter integrals can differ from $V_{qq}^\pm$ and $V_{pp}^\pm$ even with the exact spectrum, and their bias depends on feedback through the spectrum and filters.

\section{Two-mirror covariance and physicality}
\label{app:transformation}

To evaluate entanglement between the two mirrors, we express the quadratures of each mirror in units set by the mechanical frequency $\Omega$.
Let $T_\pm=\operatorname{diag}(\sqrt{\Omega/\Omega_\pm},\sqrt{\Omega_\pm/\Omega})$ be the normalization matrices.
The transformation from the mode covariances to the two-mirror covariance is
\begin{align}
 S=\frac1{\sqrt2}\begin{pmatrix}T_+&T_-\\T_+&-T_-\end{pmatrix},\qquad
 V=S(V^+\oplus V^-)S^{\mathsf T}.
\end{align}
Because this transformation is symplectic, physicality is preserved and $\det V=\det V^+\det V^-$.
The invariant entering the logarithmic negativity is
\begin{align}
 \Sigma&=\frac{\Omega_-}{\Omega_+}V_{qq}^+V_{pp}^-+\frac{\Omega_+}{\Omega_-}V_{pp}^+V_{qq}^--2V_{qp}^+V_{qp}^-.
\end{align}
For a physical covariance, $\beta(V)=\Sigma-\det V$ exceeds one exactly when $E_N>0$.
For the ordered symplectic eigenvalues $\tilde\nu_-\leq\tilde\nu_+$ of the partially transposed covariance, $\Sigma=\tilde\nu_-^2+\tilde\nu_+^2$ and $\det V=\tilde\nu_-^2\tilde\nu_+^2$.
Thus $E_N=\max\{0,-\log_2\tilde\nu_-\}$ depends on the smaller eigenvalue alone, whereas $\beta-1=(1-\tilde\nu_-^2)(\tilde\nu_+^2-1)$ also depends on the larger one.
The causal margin $\Delta_\beta=\beta(V)-1$ sets the window $1<\beta(\mathcal V)<1+2\Delta_\beta$ for every finite record in the main text and supplement.
For positive $V^\pm$, the single-mode uncertainty condition is $\det V^\pm\geq1$.
We check that both reconstructed mode covariances are positive and satisfy the uncertainty relation before applying the detection window to $\beta(\mathcal V)$.
The GIE detection rates use each reconstructed covariance directly, without projecting it onto a physical state.
The separate diagnostic in Table~\ref{tab:fluctuations} repeats the tests after substituting theoretical covariance entries.

\section{Simulation protocol and numerical results}
\label{app:numerics}
\label{app:priorcomparison}
\label{app:bias}
\label{app:fluctuations}
\label{app:additionalresults}
\label{app:earlytimes}

\subsection{Numerical protocol}
The mechanical coordinates, controller memory, previous record sample, and causal estimate start at zero in each mode, with the filter gain fixed at its stationary value.
In each Euler--Cromer step, the feedback force uses the previous sample of the homodyne record and the controller memory.
We advance momentum and then position, form the next sample from that position and the optical noise that drove the radiation-pressure kick, and update the memory and causal estimate.
We estimate the spectrum over $10^5\,\mathrm s\leq t<T$ and remove the mean of each Welch segment.
We use the largest power-of-two segment length up to $2^{22}$ samples that allows at least two segments per record.
Longer segments give finer frequency resolution around the narrow mechanical resonances, whose angular-frequency linewidths under feedback are approximately $g_{\mathrm{fb}}\Omega_\pm$.
Finite spectral windows, sampling, time stepping, and initialization can shift the numerical mean $\mathbb E_{\mathrm{num}}[\mathcal V^\pm(T)]$ away from the theoretical reconstruction $\widehat V^\pm$ obtained from the exact continuous spectrum.
Corresponding trials across settings share Gaussian inputs, and successive measurement times use longer portions of the same record.
All 13 settings are evaluated at $T=(1,2,3)\times10^6\,\mathrm s$, and all except A60 and S60 are also evaluated at $0.5\times10^6\,\mathrm s$.
For each trial and measurement time, we save the reconstructed covariance entries and the detection decision.
The simulation code and instructions are available at \href{https://github.com/Kosei103/research-materials/tree/main/gie-simulator}{\textcolor[rgb]{0,0.2,0.5}{\underline{\nolinkurl{https://github.com/Kosei103/research-materials/tree/main/gie-simulator}}}}.

\subsection{Theory values and reconstruction biases}
Table~\ref{tab:operatingtheory} compares the causal covariance $V^\pm$ with the theoretical reconstruction $\widehat V^\pm$ entry by entry.
For P30, P60, and Q60, the margin above the separability threshold in the theoretical reconstruction, $\widehat\beta-1$, exceeds the causal margin $\beta-1$ by 10.1\%, 3.1\%, and 14.5\%, respectively.
Earlier work found that at zero detuning, the reconstruction bias can increase with laser power along the GIE-enhancing angle~\cite{Hatakeyama2026}.

\par\medskip\noindent\begin{minipage}{\linewidth}
 \centering\small\setlength{\tabcolsep}{3pt}
\begin{tabular}{|l|c|r|r|r|r|r|}
\hline\hline
ID & Mode & $V_{qq}\to\widehat V_{qq}$ & $V_{pp}\to\widehat V_{pp}$ & $V_{qp}\to\widehat V_{qp}$ & $\det V^\pm\to\det\widehat V^\pm$ & $\beta\to\widehat\beta$ \\
\hline
P30 & $+$ & $1.054\to 1.017$ & $1.135\to 1.094$ & $0.2077\to 0.2077$ & $1.1531\to 1.0695$ & $1.10\to 1.11$ \\
 & $-$ & $1.001\to 0.9862$ & $1.301\to 1.275$ & $0.3875\to 0.3875$ & $1.1531\to 1.1074$ & --- \\ \hline
P60 & $+$ & $0.9747\to 0.9590$ & $1.234\to 1.208$ & $0.3556\to 0.3556$ & $1.0765\to 1.0325$ & $1.07\to 1.07$ \\
 & $-$ & $0.8631\to 0.8580$ & $1.631\to 1.610$ & $0.5758\to 0.5758$ & $1.0765\to 1.0496$ & --- \\ \hline
Q60 & $+$ & $0.9065\to 0.9002$ & $1.298\to 1.273$ & $0.1538\to 0.1538$ & $1.1531\to 1.1222$ & $1.03\to 1.04$ \\
 & $-$ & $0.7863\to 0.7857$ & $1.539\to 1.521$ & $0.2389\to 0.2389$ & $1.1531\to 1.1379$ & --- \\ \hline
O60 & $+$ & $1.355\to 1.332$ & $0.9527\to 0.9551$ & $0.2151\to 0.2151$ & $1.2444\to 1.2261$ & $1.41\to 1.41$ \\
 & $-$ & $1.670\to 1.648$ & $1.018\to 1.024$ & $0.6746\to 0.6746$ & $1.2444\to 1.2315$ & --- \\ \hline
O500 & $+$ & $3.426\to 3.426$ & $0.6216\to 0.6641$ & $0.8593\to 0.8593$ & $1.3912\to 1.5371$ & $8.62\to 9.09$ \\
 & $-$ & $6.557\to 6.512$ & $6.654\to 6.673$ & $6.499\to 6.499$ & $1.3912\to 1.2117$ & --- \\ \hline
\hline\hline
\end{tabular}
\par\smallskip
 \captionof{table}{Causal conditional covariance $V^\pm$ and theoretical reconstruction $\widehat V^\pm$ for the five settings in FIG.~\ref{fig:earlydetection}.
 The determinants refer to individual modes, and $\beta$ and $\widehat\beta$ are evaluated for the two-mirror state.
 Extra digits in the determinants resolve their distance from the physicality bound.}
 \label{tab:operatingtheory}
\end{minipage}

\subsection{Finite-record covariance fluctuations}
The values of $\det V^+$ and $\det V^-$ agree to the precision shown in Table~\ref{tab:operatingtheory}, although their finite-record estimates can fluctuate by different amounts.
Table~\ref{tab:fluctuations} compares the trial-to-trial spread in the differential-mode determinant with its distance from the physicality bound in the theoretical reconstruction.
\par\medskip\noindent\begin{minipage}{\linewidth}
 \centering\small\setlength{\tabcolsep}{4pt}
\begin{tabular}{|l|r|r|r|r|r|r|r|}
\hline
ID & RSD (\%) & $\sigma(\mathcal V_{qp}^{-})$ & $\sigma(\det\mathcal V^{-})$ & $\det\widehat V^{-}-1$ & Phys. (\%) & GIE (\%) & Exact $V_{qp}$ (\%) \\ \hline
P30 & 2.6, 3.0, 32.0 & 0.124 & 0.108 & 0.107 & 91.5 & 86.0 & 97.5 \\ \hline
P60 & 1.9, 2.6, 36.8 & 0.211 & 0.271 & 0.0496 & 54.0 & 46.0 & 83.5 \\ \hline
Q60 & 3.0, 3.2, 60.5 & 0.140 & 0.106 & 0.138 & 90.5 & 68.5 & 88.5 \\ \hline
O60 & 2.5, 3.4, 33.8 & 0.222 & 0.356 & 0.232 & 83.0 & 83.0 & 100.0 \\ \hline
O500 & 1.6, 3.5, 30.0 & 1.93 & 27.5 & 0.212 & 47.0 & 9.5 & 76.5 \\ \hline
\end{tabular}
\par\smallskip
 \captionof{table}{Finite-record fluctuations at $T=3\times10^6\,\mathrm s$, using all trials.
 RSD gives the relative standard deviations of $\mathcal V_{qq}^-$, $\mathcal V_{pp}^-$, and $\mathcal V_{qp}^-$, in that order.
 ``Phys.'' gives the percentage of all trials with a physical covariance in both modes, and ``GIE'' gives the percentage of all trials that also pass the entanglement test in Eq.~\eqref{eq:detectionwindow}.
 ``Exact $V_{qp}$'' gives the diagnostic rate obtained by replacing each mode's reconstructed position--momentum covariance with its causal theoretical value $V_{qp}^\pm$ while retaining each trial's diagonal entries.}
 \label{tab:fluctuations}
\end{minipage}\par\medskip

At $T=3\times10^6\,\mathrm s$, 53.0\% of O500 reconstructions are nonphysical, 37.0\% are physical but lie below the detection window, and 0.5\% are physical but lie above it.
At this setting, the margin above the physicality bound is $\det V^- -1=0.391$ for the causal state and $\det\widehat V^- -1=0.212$ for the theoretical reconstruction.
The O500 diagnostic gives 11.0\% when only $\mathcal V_{qp}^+$ is replaced by its causal theoretical value, 58.0\% when only $\mathcal V_{qp}^-$ is replaced, and 76.5\% when both are replaced.

At three million seconds, the spread of the differential-mode determinant relative to its distance from the physicality bound, $\sigma(\det\mathcal V^-)/(\det\widehat V^--1)$, is $0.533$ (M60), $1.54$ (O60), and $1.01$ (P30).

\subsection{Comparison of homodyne angles and laser powers}

Table~\ref{tab:allsettings} groups the simulated settings by homodyne angle.
\par\medskip\noindent\begin{minipage}{\linewidth}
\begin{minipage}[t]{.58\textwidth}
\vspace{0pt}
 \centering\footnotesize\setlength{\tabcolsep}{2pt}
\begin{tabular}{|l|c|r|r|r|r|r|}
\hline\hline
ID & Symbol & $P_{\mathrm{in}}$ (nW) & $\theta$ (rad) & $E_N$ & $\beta\to\widehat\beta$ & Rate (\%) \\
\hline
P30 & \textcolor{opphase}{$\square$} & 30 & $\pi/2$ & 0.130 & $1.10\to 1.11$ & 86.0 \\ \hline
P60 & \textcolor{opphase}{$\bullet$} & 60 & $\pi/2$ & 0.136 & $1.07\to 1.07$ & 46.0 \\ \hline
P200 & \textcolor{opphase}{$\bigstar$} & 200 & $\pi/2$ & 0.0719 & $1.01\to 1.01$ & 1.5 \\ \hline
O30 & \textcolor{opgreen}{$\circ$} & 30 & 2.462 & 0.105 & $1.17\to 1.19$ & 91.5 \\ \hline
O60 & \textcolor{opgreen}{$\times$} & 60 & 2.548 & 0.277 & $1.41\to 1.41$ & 83.0 \\ \hline
O200 & \textcolor{opgreen}{$\blacksquare$} & 200 & 2.809 & 0.676 & $2.68\to 2.74$ & 20.5 \\ \hline
O500 & \textcolor{opgreen}{$\blacktriangle$} & 500 & 2.988 & 1.21 & $8.62\to 9.09$ & 9.5 \\ \hline
Q60 & \textcolor{oporange}{$\blacktriangleleft$} & 60 & $\pi/4$ & 0.0586 & $1.03\to 1.04$ & 68.5 \\ \hline
Q200 & \textcolor{oporange}{$\bigstar$} & 200 & $\pi/4$ & 0.0498 & $1.01\to 1.01$ & 14.5 \\ \hline
A60 & \textcolor{opyellow}{$+$} & 60 & $3\pi/4$ & 0.278 & $1.30\to 1.31$ & 63.5 \\ \hline
A200 & \textcolor{opyellow}{$\blacktriangle$} & 200 & $3\pi/4$ & 0.206 & $1.11\to 1.11$ & 4.5 \\ \hline
S60 & \textcolor{opmagenta}{$\blacklozenge$} & 60 & 2.484 & 0.287 & $1.38\to 1.39$ & 77.0 \\ \hline
M60 & \textcolor{opmagenta}{$\circ$} & 60 & 2.695 & 0.181 & $1.35\to 1.34$ & 90.5 \\ \hline
\hline\hline
\end{tabular}
\par\smallskip
 \captionof{table}{Homodyne angles, laser powers, and detection rates for all 13 settings.
 The symbols identify all settings in FIG.~\ref{fig:alloperatingmap} and the five representative settings in FIG.~\ref{fig:operatingmap}.
 P denotes phase measurement ($\theta=\pi/2$), O denotes $\theta=\theta_{\mathrm{opt}}^+$, and Q and A denote $\theta=\pi/4$ and $\theta=3\pi/4$, respectively.
 S60 and M60 minimize $V_{pp}^+$ and $V_{pp}^-$ at 60 nW.
 $E_N$ and $\beta$ refer to the causal state, $\widehat\beta$ to the theoretical reconstruction, and the rate to the simulations at three million seconds.}
 \label{tab:allsettings}
\end{minipage}\hfill
\begin{minipage}[t]{.39\textwidth}
\vspace{0pt}
 \centering
 \includegraphics[width=\linewidth]{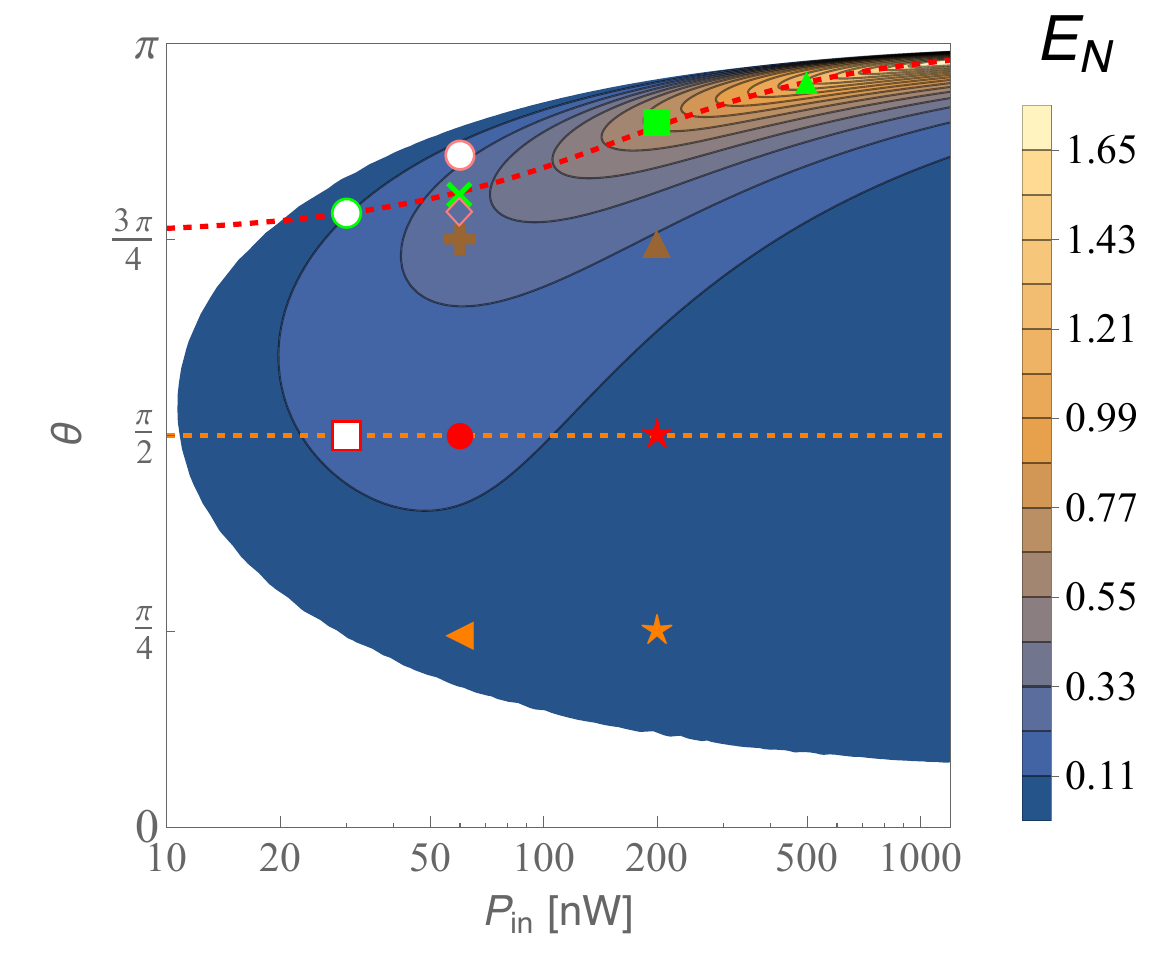}
 \captionof{figure}{Causal logarithmic negativity and all 13 simulated settings.
 Table~\ref{tab:allsettings} identifies the symbols.}
 \label{fig:alloperatingmap}
\end{minipage}
\end{minipage}

At 60~nW, the causal logarithmic negativity is 0.278 at $\theta=3\pi/4$ (A60, $135^\circ$) and 0.277 at $\theta=\theta_{\mathrm{opt}}^+$ (O60, $146^\circ$).
From A60 to O60, the squared position response $c_\pm^2\propto\sin^2\theta$ decreases by 37\%, and the margin above the physicality bound in the theoretical reconstruction, $\det\widehat V^--1$, increases from 0.126 to 0.232.
At three million seconds, the standard deviation of $\det\mathcal V^-$ is 0.44 at A60 and 0.36 at O60.
Both modes pass the physicality test in 136 of 200 trials at A60 and 166 of 200 at O60.
Of the 200 paired trials, 126 give a GIE detection at both angles, 40 only at O60, and one only at A60, giving detection rates of 83.0\% at O60 and 63.5\% at A60.

\par\medskip\noindent\begin{minipage}{\textwidth}
In all four angle families, raising the power from 60 to 200 nW lowers the detection rate at three million seconds (FIGS.~\ref{fig:additional_optimal}--\ref{fig:additional_negative_mix}).
\par\smallskip
\begin{minipage}[t]{.48\textwidth}
 \centering
 \includegraphics[width=.93\linewidth]{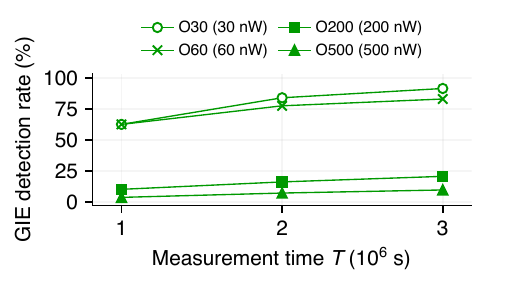}
 \captionof{figure}{GIE detection rates along $\theta_{\mathrm{opt}}^+(P_{\mathrm{in}})$.}
 \label{fig:additional_optimal}
\end{minipage}\hfill
\begin{minipage}[t]{.48\textwidth}
 \centering
 \includegraphics[width=.93\linewidth]{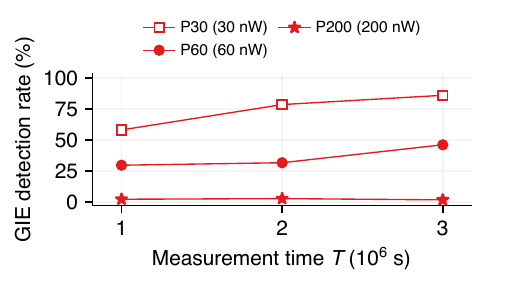}
 \captionof{figure}{GIE detection rates for phase measurement ($\theta=\pi/2$).}
 \label{fig:additional_phase}
\end{minipage}
\end{minipage}

\par\medskip\noindent\begin{minipage}{\textwidth}
\begin{minipage}[t]{.48\textwidth}
 \centering
 \includegraphics[width=.93\linewidth]{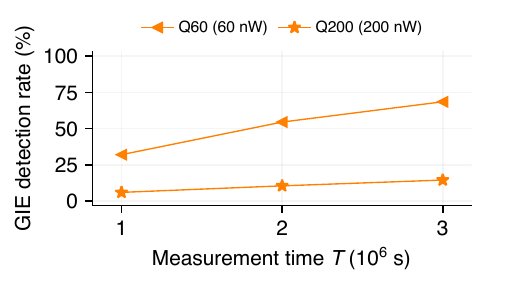}
 \captionof{figure}{GIE detection rates at $\theta=\pi/4$.}
 \label{fig:additional_positive_mix}
\end{minipage}\hfill
\begin{minipage}[t]{.48\textwidth}
 \centering
 \includegraphics[width=.93\linewidth]{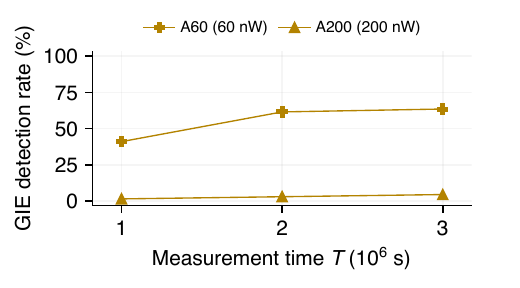}
 \captionof{figure}{GIE detection rates at $\theta=3\pi/4$.}
 \label{fig:additional_negative_mix}
\end{minipage}
\end{minipage}

\par\medskip\noindent\begin{minipage}{\linewidth}
\begin{minipage}[c]{.48\linewidth}
 \centering
 \includegraphics[width=.93\linewidth]{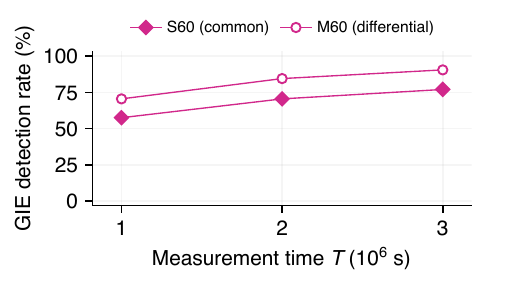}
 \captionof{figure}{GIE detection rates at the angles that minimize the common-mode (S60) or differential-mode (M60) momentum variance at 60 nW.}
 \label{fig:momentum_minima}
\end{minipage}\hfill
\begin{minipage}[c]{.48\linewidth}
The angle in Eq.~\eqref{eq:angle} minimizes the common-mode filter frequency $\omega_\theta^+$ \cite{Fukuzumi2026}.
For FIG.~\ref{fig:momentum_minima} we instead minimize each mode's causal momentum variance over $\theta$ at fixed power using Eq.~\eqref{eq:stationarycovariance}.
The common-mode minimum is $V_{pp}^+=0.9472$ at $\theta=2.484$ rad (S60).
The differential-mode minimum is $V_{pp}^-=0.9177$ at $\theta=2.695$ rad (M60).
\end{minipage}
\end{minipage}

\end{document}